# Gigacount-per-second single-photon detection with sub-50-ps timing jitter using superconducting nanowires

Dianpeng Wang,[1,2,3,†] Jia Huang,[1,2,†] Hao Liu,[1,2,3] Haoji Wang,[1,2,3] Hongxin Xu,[1,2] Huiqin Yu,[1,2] Jiamin Xiong,[1,2] Zhiyun Shu,[1,2] Lixing You,[1,2,3] Hao Li,[1,2,3,*]

[1]*Shanghai Key Laboratory of Superconductor Integrated Circuit Technology, Shanghai Institute of Microsystem and Information Technology, Chinese Academy of Sciences, Shanghai 200050, China*

[2]*National Key Laboratory of Materials for Integrated Circuits, Shanghai Institute of Microsystem and Information Technology, Chinese Academy of Sciences, Shanghai 200050, China*

[3]*Center of Materials Science and Optoelectronics Engineering, University of Chinese Academy of Sciences, Beijing 100049, China*

**Address all correspondence to Hao Li lihao@mail.sim.ac.cn*

*†These authors contributed equally to this work.*

**Abstract**: High-throughput single-photon detection with high temporal resolution remains a critical bottleneck in advanced photonic systems. Despite remarkable advances in superconducting nanowire single-photon detectors (SNSPDs) that have enabled deep-space laser communication and high-rate quantum key distribution, achieving gigacount-per-second (Gcps) detection rates with picosecond timing precision simultaneously remains challenging owing to the trade-off between count rate and timing jitter arising from the interplay between intrinsic nanowire recovery dynamics and readout circuitry. Here, we address this challenge by combining parallel-operated superconducting nanowires with memory-configurable readout (MCR). By matching the electrical memory timescale to the intrinsic nanowire recovery timescale and employing pole-zero compensation, this architecture suppresses readout-induced timing degradation, preserves stable operation, and mitigates the trade-off between count rate and timing jitter. The fabricated detector system with 32 nanowires achieves an average timing jitter of 17.1 ps at low count rates, maintains 47 ps timing jitter at an aggregate count rate of 1 Gcps with an absolute system detection efficiency (SDE) of 54.8%, and reaches a maximum SDE of 75.1% and aggregate count rate of 4.5 Gcps. These results open a new route to high-throughput, high-time-resolution single-photon detection for photonic sensing, communication, and quantum optical systems.

## 1 Introduction

The ability to detect individual photons with high temporal resolution is fundamental to a growing range of advanced photonic technologies[1-4]. In quantum communications, single photons serve as carriers of quantum information, where high-speed photon detection is essential for increasing communication throughput and improving information transmission efficiency[5-7]. In long-range and deep-space optical communications, the extremely low photon flux at the receiver makes efficient photon utilization and precise arrival-time determination critical for reliable signal recovery[8-10]. Beyond communications, time-resolved photon detection underpins applications in quantum optics[11-13], optical ranging[14-16], spectroscopy[17, 18], and photon-limited sensing[19, 20], where the temporal information carried by individual photons provides access to physical processes that cannot be resolved through conventional intensity measurements. As these technologies continue to advance, the demand for photon-detection systems is shifting beyond high sensitivity toward the simultaneous achievement of high detection throughput, precise temporal resolution, and reliable operation under dynamically varying photon fluxes.

Different approaches, including spatially parallelized single-photon avalanche diode (SPAD) arrays and superconducting detector arrays, have demonstrated gigacount-per-second (Gcps) detection capabilities by distributing photon events across multiple detection elements[21-23]. The ability to preserve precise photon-arrival-time information at high event rates is equally important, where detection throughput and temporal resolution directly influence the achievable data rate. In quantum communications, for example, a 14-pixel superconducting nanowire single-photon detector (SNSPD) operating at 320 Mcps with a system detection efficiency of 64% and a timing jitter of 58 ps enabled a time-bin quantum key distribution system to achieve a secret key rate of 64 Mbps over a 10-km fiber link[5, 24]. In deep-space optical communications, NASA's Deep Space Optical Communications (DSOC) project has further demonstrated the capabilities of large-scale SNSPD arrays for photon-starved interplanetary links. Its 64-pixel SNSPD receiver exhibited a timing jitter of approximately 157 ps at a detection rate of 500 Mcps, while the complete ground receiver system successfully decoded data at rates of up to 267 Mbps[8]. These demonstrations highlight the importance of jointly optimizing detection throughput and temporal resolution in photon-starved optical communication systems, where both parameters directly influence the achievable communication performance. Beyond peak performance, practical photonic systems must also maintain reliable operation under dynamically varying photon fluxes. Thus, the development of next-generation photon-detection systems calls for a balanced optimization of detection throughput, temporal resolution, and operational stability.

Among available single-photon detection technologies, SNSPD offer a particularly attractive combination of high detection efficiency[25-28], low dark count rates[29, 30], and excellent temporal resolution[20]. To further increase detection throughput, multichannel SNSPD architectures, particularly interleaved configurations[22, 24, 31-33], enable multiple detection elements to operate in parallel within a compact device structure, which has achieved a maximum count rate of 10 Gcps[23]. Despite these advances, maintaining precise timing information and stable operation at high aggregate count rates remains a significant challenge. In high-flux photon counting, the readout time constants interact with the recovery of the detector and can limit the performance of the whole system. Conventional AC-coupled readout circuits exhibit finite electrical memory[34-36], which can lead to baseline drift and systematic timing offsets, compromising the accuracy of photon-arrival-time measurements. Furthermore, charge accumulation in the readout network can compress the detector operating margin, causing the actual operating point to deviate from its nominal bias condition as the photon flux increases. In previous SNSPD systems developed for DSOC, DC-coupled readout has been employed to mitigate readout-induced baseline variations and improve operational stability[8, 32, 34]. However, achieving high timing resolution remains challenging with DC-coupled readout, because the noise characteristics of the readout chain directly influence the temporal resolution. For interleaved SNSPD arrays, an additional concern is the possibility of array-wide latching: when an individual nanowire enters a resistive state, the resulting extended resistive region can span the interleaved structure, driving the entire array into a latched state. These limitations become particularly critical in applications involving high and dynamically varying photon fluxes, where both timing fidelity and uninterrupted detector operation must be maintained.

In this work, we demonstrate a 32-channel SNSPD system that combines Gcps throughput with sub-50-ps timing jitter under simultaneous multichannel operation. The system achieves an average timing jitter of 17.1 ps at low count rates and maintains a time-walk-corrected[32, 37, 38] timing jitter of 47 ps at an aggregate count rate of 1 Gcps, and reaches a maximum aggregate count rate of 4.5 Gcps. This performance is enabled by the memory-configurable readout (MCR) architecture[39], in which the detector and its AC-coupled readout are co-designed so that the electrical memory of the readout matches the recovery time of the detector. This approach addresses the long-standing limitations of conventional AC-coupled readout by suppressing baseline accumulation and operating-point compression. Consequently, the maximum achievable count rate is governed primarily by the intrinsic recovery dynamics of the superconducting nanowires rather than by the limitations of the readout circuitry.

# 2 Results

## 2.1 System Architecture

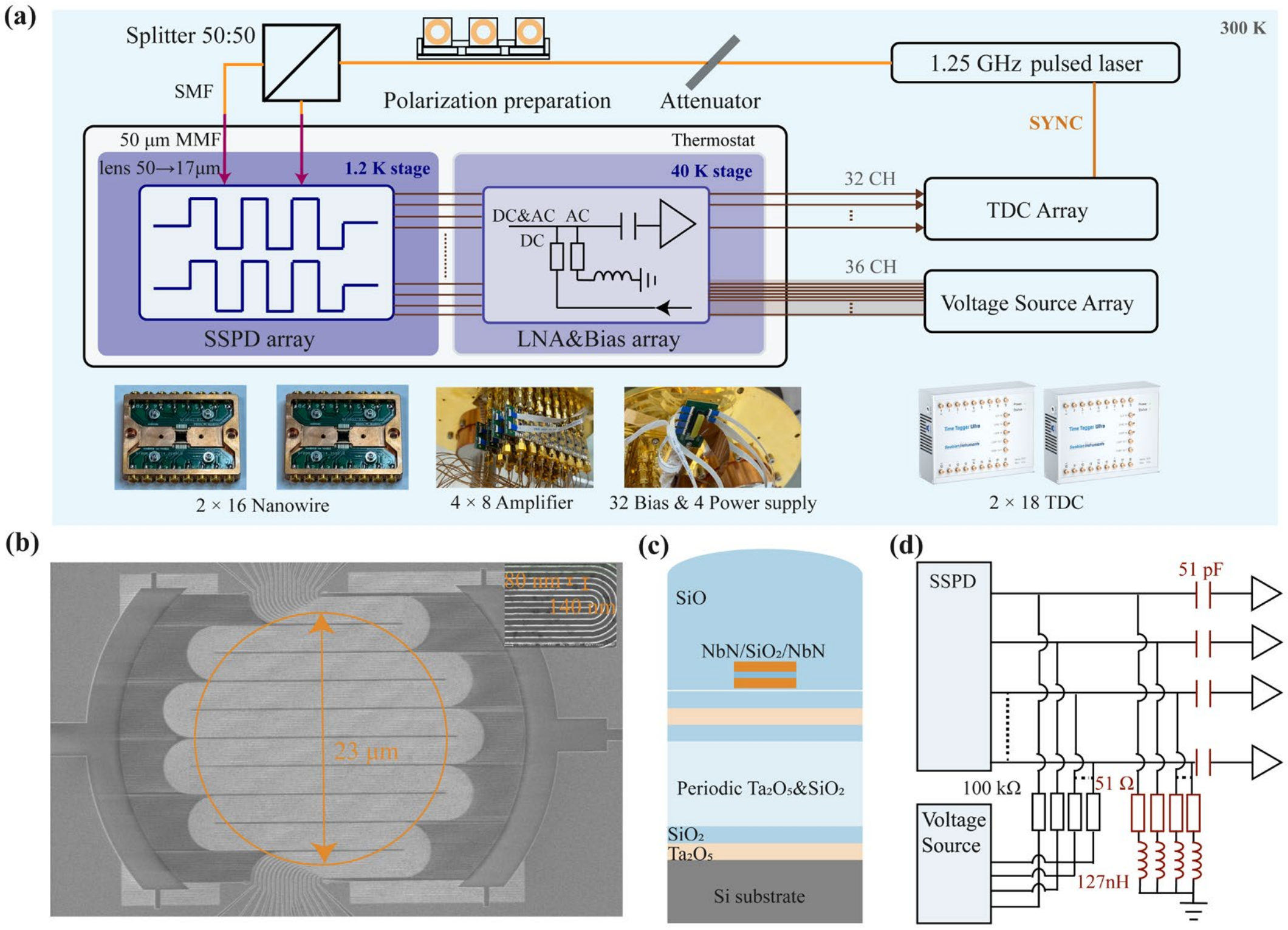

**Fig. 1**. Architecture and implementation of the 32-channel SNSPD system. (a) Schematic of the 32-channel SNSPD system, including the optical input setup, nanowire array and readout assemblies, TDC array, and voltage source array. Photographs of the fabricated nanowire devices, cryogenic amplifier boards, bias and power supply units, and TDC modules are shown below. (b) Scanning electron microscopy image of the nanowire structure, with the orange arrow indicating a characteristic dimension of 23 μm. (c) Schematic cross-sectional view of the multilayer structure comprising the NbN/$SiO_2$/NbN nanowires and the high-reflectivity dielectric stack. (d) Schematic of the array-based MCR readout architecture.

The overall architecture of the 32-channel SNSPD system is illustrated in Fig. 1(a). For optical input, a 1.25 GHz picosecond pulsed laser (QuantumCTek QPLS-B20) operating at 1550 nm delivers light through a single-mode fiber. The optical power and polarization state are adjusted using a fiber-optic attenuator (Keysight 81570A) and a three-paddle fiber polarization controller, respectively, before the laser is directed into a 50:50 fiber splitter. The output single-mode fiber is connected to a 50-μm-core multimode fiber (MMF) through a fiber-optic adapter. The MMF enters the cryostat through a vacuum feedthrough and terminates in a focusing lens that reduces the beam diameter to approximately 17 μm. The focused beam is manually aligned with the photosensitive area of the SNSPD array. On the electrical side, the 32-channel detector, comprising two 16-channel SNSPD arrays, is connected via cryogenic coaxial cables to a custom-designed low-noise amplifier (LNA) array operating at the 40 K stage. A resistor-based bias scheme is employed, together with the MCR readout architecture[39]. The bias signals are supplied by a custom microcontroller-based voltage source located outside the cryostat and connected to the 40 K bias array through high-density interconnects and microstrip lines[40]. The amplified detector signals are transmitted through cryogenic coaxial cables to an external time-to-digital converter (TDC) array consisting of two 18-channel Time Tagger Ultra units. The two TDC units are synchronized using an external synchronizer to establish a common timing reference for multichannel event acquisition. In addition, the system employs a GM cryocooler for precooling at 40 and 4 K, followed by a $^4He$ sorption cooling module anchored to the 4 K stage, achieving a base temperature of 1.2 K.

Figure 1(b) shows a scanning electron microscopy image of the SNSPD structure. The 32-channel detector is implemented using two 16-channel interleaved SNSPD arrays, each with a circular photosensitive area of 23 μm in diameter. The nanowire width and pitch are 80 and 140 nm, respectively. Figure 1(c) illustrates the multilayer device structure. A distributed Bragg reflector, consisting of 15 alternating $Ta_2O_5/SiO_2$ layers, is deposited on a silicon substrate by ion-beam sputtering. The active detection region is formed by a $NbN/SiO_2/NbN$ multilayer[25], with respective thicknesses of 6/3/6 nm, deposited by magnetron sputtering. An additional 360-nm-thick SiO layer is subsequently deposited above the nanowires by electron-beam evaporation to reduce the polarization sensitivity of the detector, thereby mitigating the detection-efficiency degradation associated with polarization averaging in MMF coupling.

Figure 1(d) illustrates the array-based bias and amplification circuit incorporating the MCR readout architecture. The detector and its readout are co-designed rather than treated as separate blocks: the electrical memory of the readout is matched to the intrinsic recovery time of the nanowire, so that the charge deposited on the coupling capacitor by a detection event is cleared within the detector's own recovery. A resistor-based bias configuration is adopted, with the primary coupling capacitor set to 51 pF to match the readout timescale to the intrinsic dead time of the nanowire. Following the MCR design principle, an additional RL damping branch is introduced to tailor the pole structure of the readout network[39]. This branch, comprising a 51 Ω resistor and a 127 nH inductor, is positioned close to the primary coupling capacitor and provides an additional current path from the common node to ground. By appropriately configuring the readout-network dynamics, the MCR architecture matches the electrical memory time to the intrinsic detector recovery timescale, thereby suppressing baseline drift under high-count-rate operation. Consequently, the detector operating point remains stable under dynamically varying photon flux, without requiring bias-current readjustment as the count rate increases. Furthermore, the additional damping branch provides an anti-latching current path, enhancing the robustness of the SNSPD array against transient electromagnetic disturbances.

## 2.2 Basic Performance

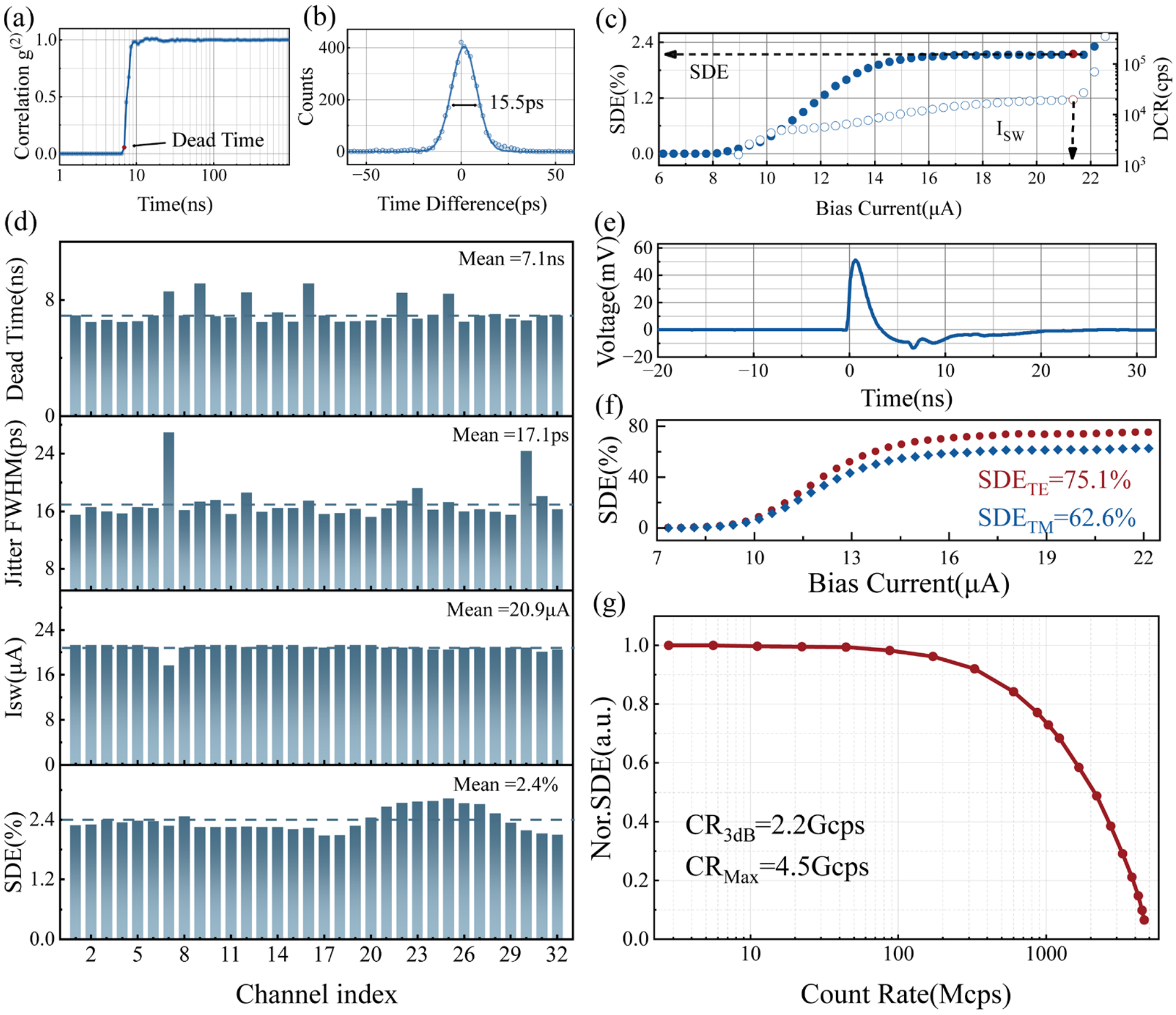

**Fig. 2**. Performance characterization of the 32-channel SNSPD system. (a) Second-order autocorrelation function $g^{(2)}(\tau)$ of Channel 1, with the dead time defined by the onset of the autocorrelation recovery (red dot). (b) Timing jitter histogram of Channel 1, yielding a full width at half maximum (FWHM) of 15.5 ps at a low count rate. (c) System detection efficiency (SDE) and dark count rate (DCR) as functions of bias current for Channel 1. The switching current $I_{sw}$ is defined as the bias current just before the onset of the rapid rise in intrinsic dark counts, while the SDE is determined from the saturation plateau. (d) Channel-to-channel distributions of dead time, timing jitter (FWHM), $I_{sw}$, and SDE across all 32 channels, with mean values of 7.1 ns, 17.1 ps, 20.9 μA, and 2.4 %, respectively. (e) Representative output pulse waveform of Channel 1, exhibiting a bipolar profile with a pronounced negative-voltage component introduced by the MCR readout architecture. (f) Polarization-dependent SDE of the SNSPD array under transverse-electric (TE) and transverse-magnetic (TM) polarized illumination, yielding SDEs of 75.1% and 62.6%, respectively. (g) Normalized SDE as a function of count rate, showing a 3-dB count rate of 2.2 Gcps and a maximum recorded count rate of 4.5 Gcps for the parallel detection system. Count rates exceeding the sustained data-transfer limit of the TDC were measured with an event divider (see Appendix C).

The fundamental performance of the SNSPD system was characterized, as summarized in Fig. 2. First, the laser input was replaced with a continuous-wave laser, and the count rate was adjusted to 2 Mcps. The dead time of each detector channel was then characterized by measuring its second-order autocorrelation function, as shown in Fig. 2(a). The autocorrelation function begins to deviate from zero at approximately 6-7 ns and fully recovers to unity at approximately 10 ns, indicating a detector dead time of 6-7 ns and a complete recovery time of approximately 10 ns. In this work, the onset of the autocorrelation recovery, marked by the red dot, is adopted as the operational definition of the detector dead time. Subsequently, the laser input was switched to a 20 MHz femtosecond pulsed laser (Carmel X-1550), and a high-resolution oscilloscope (LeCroy WavePro 804HD) was used to characterize the timing jitter of the individual channels at low count rates. As shown in Fig. 2(b), Channel 1 exhibits a minimum timing jitter of 15.5 ps FWHM at a bias current of 21 μA. Figure 2(c) shows the bias-current-dependent SDE and DCR characteristics of Channel 1. The switching current $I_{sw}$ is operationally defined as the bias current immediately preceding the rapid increase in intrinsic dark counts, while the SDE is determined from the saturated efficiency plateau. Figure 2(d) summarizes the channel-to-channel distributions of dead time, timing jitter (FWHM), $I_{sw}$, and SDE across the 32 channels, yielding mean values of 7.1 ns, 17.1 ps, 20.9 μA, and 2.4%, respectively. Two channel-specific issues are worth noting. Channel 7 exhibits no discernible SDE saturation plateau because of a nanowire defect (see Appendix B). Its substantially lower switching current is also accompanied by a notably larger timing jitter than those of the other channels. In addition, enabling Channel 25 during simultaneous operation of the entire array introduced substantial noise interference into the detection system. Subsequent inspection confirmed that the issue originated from poor electrical connector contact rather than the detector itself, and that Channel 25 was functioning normally. However, as the system is currently deployed at another institution for laser communication experiments, further measurements and data refinement could not be performed. Therefore, Channel 25 was excluded from the parallel characterization, and the remaining 31 channels were operated simultaneously in the subsequent system-level measurements.

Figure 2(e) shows the output pulse waveform of Channel 1, acquired using the waveform-averaging mode of the oscilloscope with 100 averages. Owing to the MCR readout architecture, the output waveform exhibits a pronounced negative-voltage component, transforming the conventional quasi-unipolar detection pulse into a bipolar waveform[39]. A sharp feature is also observed at approximately 7 ns, which originates from signal reflection at the amplifier input port and does not affect the detector performance. The waveform visually takes more than 20 ns to return to its baseline; the arrival of a subsequent photon during this interval can introduce timing walk, highlighting the importance of the readout response in high-count-rate timing measurements. Figure 2(f) presents the polarization-dependent SDE of the SNSPD array under TE- and TM-polarized illumination. The measured SDE are 75.1% and 62.6%, respectively, corresponding to a polarization-dependent efficiency ratio of approximately 1.2. This relatively weak polarization dependence is attributed to the incorporation of the SiO dielectric layer, which mitigates polarization sensitivity in the multilayer detector structure; in addition, the multimode fiber used in the experiment scrambles the polarization modes, further reducing the measured polarization dependence. Figure 2(g) shows the normalized SDE as a function of the total count rate of the parallel detection system. At 1 Gcps, the normalized SDE remains approximately 0.73 relative to its low-flux value, corresponding to an absolute SDE of 54.8% under TE-polarized illumination. The system achieves a 3-dB count rate of 2.2 Gcps and a maximum recorded count rate of 4.5 Gcps. The latter is in close agreement with the estimated maximum count rate of 4.36 Gcps calculated from the mean channel dead time and the 31 simultaneously operating channels. The small discrepancy is attributable to the operational definition of dead time, which does not exactly coincide with the fully inactive interval assumed in the count-rate estimate. The agreement also holds for the roll-off: a non-paralyzable dead-time model using only the mean channel dead time of 7.1 ns predicts a normalized SDE of 0.77 at 1 Gcps (measured 0.73) and a 3-dB count rate of 2.18 Gcps (measured 2.2 Gcps). The count-rate dependence of the array efficiency up to the 3-dB point is thus described by the intrinsic recovery of the nanowire alone, leaving no observable count-rate-dependent loss from the readout network.

The system targets next-generation high-speed Earth-Moon optical communication applications[41]. A 50-μm-core MMF is employed for optical coupling. Under well-shielded room-temperature conditions, the measured DCR is approximately 10 Kcps per channel, with a total DCR of approximately 300 Kcps across the array. This background is primarily associated with blackbody radiation entering through the room-temperature end of the MMF. Fiber-based filtering can be implemented to suppress such background counts when necessary[29]. However, given that the total DCR accounts for only approximately 0.03% of the intended operating count rate of 1 Gcps, we did not incorporate additional fiber filtering in the present system, as its contribution to the overall detection events is negligible for the targeted high-speed optical communication application.

## 2.3 Jitter Performance & Time-walk Correction

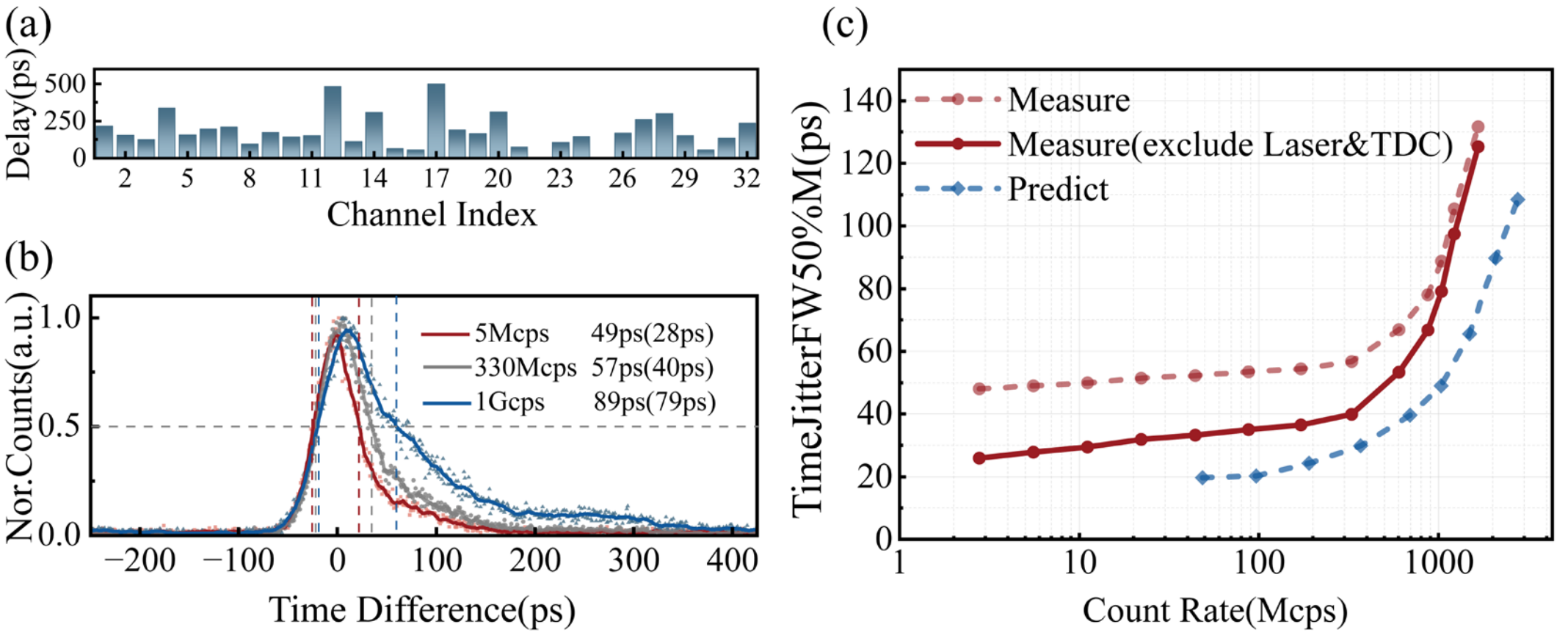

**Fig. 3**. Timing alignment and timing jitter characterization. (a) Delays applied to individual channels by the TDC to align the timing offsets between different channels. (b) Normalized coincidence histograms after timing alignment at count rates of 5, 330, and 1000 Mcps, with measured full width at 50% of the maximum (FW50%M) values of 49, 57, and 89 ps, respectively. After deconvolution of the laser and TDC contributions, the corresponding intrinsic timing jitters are 28, 40, and 79 ps. (c) Measured FW50%M (dashed red line) and the intrinsic SNSPD system timing jitter after subtracting peripheral contributions (solid red line) as a function of count rate. The dashed blue line represents the predicted SNSPD system timing jitter extrapolated from the single-channel measurement results of Channel 1.

To evaluate the timing performance of the multichannel SNSPD system, channel-to-channel timing alignment was first performed to compensate for propagation delays introduced by nonidealities in the electrical readout paths. Although the readout paths were designed to have approximately equal lengths, residual timing offsets arise from factors such as imperfect length matching in the nanowire fan-out interconnects, variations in detector bias currents, and channel-dependent amplifier gains. To characterize and compensate for these offsets, the repetition rate of the QuantumCTek QPLS-B20 pulsed laser was reduced to 800 KHz, providing a low-rate optical pulse train for channel alignment. The TDC allows individual hardware delays to be configured through its software interface, enabling compensation for the relative timing offsets among channels. The applied channel delays are summarized in Fig. 3(a). Owing to the approximately equal-length readout paths, the maximum channel-to-channel delay correction is less than 500 ps.

After timing alignment, the laser repetition rate was restored to 1.25 GHz. The built-in combiner function of the TDC software was then used to merge the timestamps from all active detection channels into a single virtual channel. Coincidence measurements between the combined detection timestamps and the laser synchronization signal (125 MHz for the 1.25 GHz pulse train) were performed to characterize the system timing jitter. Figure 3(b) shows the normalized coincidence distributions measured at total count rates of 5, 330, and 1000 Mcps, yielding FW50%M values of 49, 57, and 89 ps, respectively. The timing contributions from the peripheral instruments, including the picosecond laser (~30 ps FWHM) and the TDC (~27 ps FWHM), were deconvolved from the measured distributions. The resulting intrinsic SNSPD-system timing jitter, expressed in FW50%M, is 28, 40, and 79 ps, respectively. Here, FW50%M is used instead of FWHM because the coincidence distributions exhibit increasingly non-Gaussian profiles with pronounced temporal tails at high count rates. The results reveal a progressive degradation in timing performance as the total count rate increases, accompanied by an increasingly asymmetric temporal distribution.

Figure 3(c) summarizes the timing jitter as a function of the total count rate. The dashed red curve represents the measured FW50%M of the parallel detection system, whereas the solid red curve shows the corresponding intrinsic SNSPD-system timing jitter after deconvolution of the laser and TDC contributions. For comparison, the dashed blue curve represents the predicted system timing jitter extrapolated from the single-channel measurements of Channel 1, taking into account the measured count-rate distribution among the channels. The predicted timing jitter is substantially lower than that measured during parallel operation, indicating additional timing degradation associated with multichannel operation. Several factors contribute to this discrepancy. First, the optimal bias conditions differ between isolated-channel and parallel operation. When a single channel is characterized independently, its bias current can be set close to its switching current $I_{sw}$. In contrast, simultaneous operation requires a reduced bias level to mitigate thermal crosstalk among neighboring pixels (see Appendix A). Accordingly, the bias current of each pixel was set to approximately 0.77 $I_{sw}$ during parallel operation, which can lead to increased timing jitter. Second, electrical crosstalk is a potential source of additional timing fluctuations in a multichannel readout system[8]; however, no significant electrical crosstalk was observed in the present measurements. Third, residual channel-to-channel timing offsets may become more pronounced at high count rates. Although the initial alignment was performed using a low-repetition-rate pulse train, the timing centroid of each channel can shift with its operating count rate. Because the individual channels do not operate at exactly the same count rate, these rate-dependent timing shifts can introduce residual misalignment in the combined coincidence distribution.

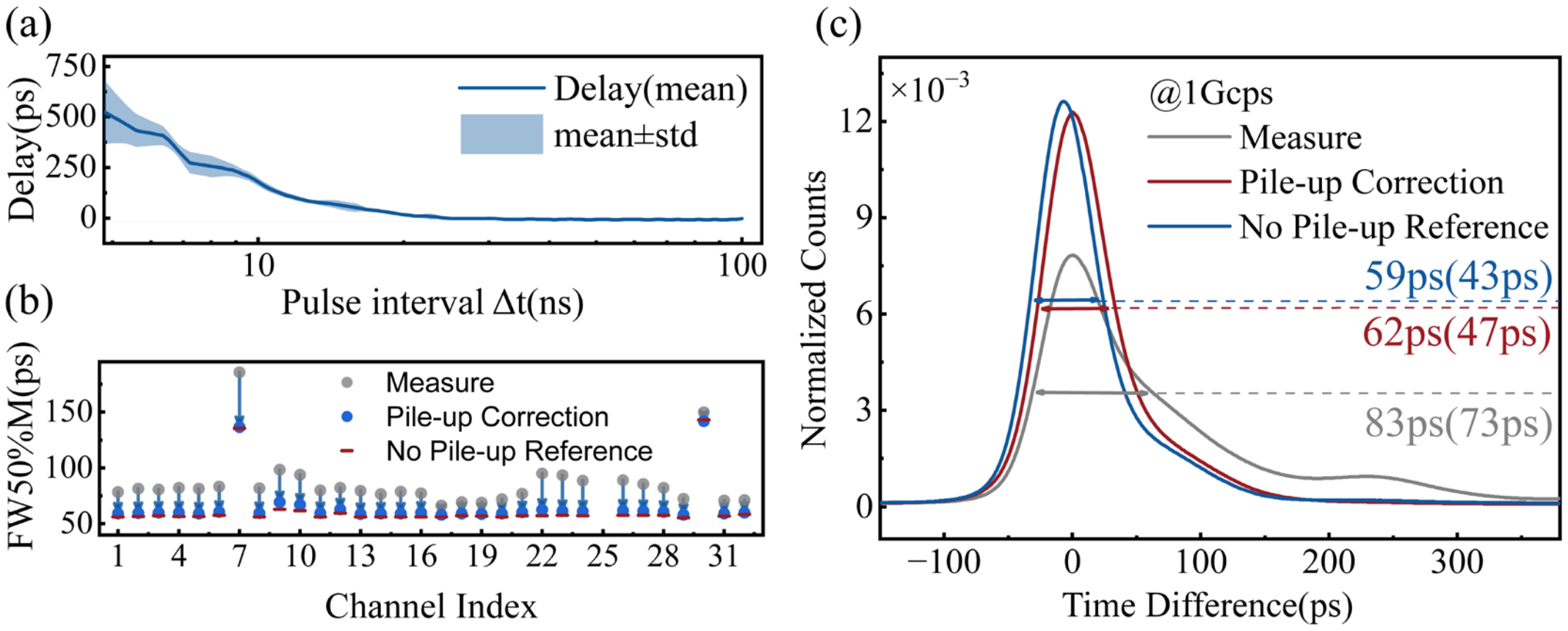

**Fig. 4**. Time walk correction for the SNSPD system at a count rate of 1 Gcps. (a) Time walk correction

curves. The solid blue line represents the mean correction curve across all channels, and the blue shaded region indicates the $\pm 1$ standard deviation error band. (b) Timing jitter for each channel before and after time walk correction, along with the no pile-up reference jitter. (c) Timing jitter distributions. The jitters are 83, 62, and 59 ps for the uncorrected, pile-up corrected, and ideal (no-pile-up) cases, respectively. After deconvolving the contributions from the ps laser and TDC, the intrinsic system jitters are determined to be 73, 47, and 43 ps. It should be noted that a fine alignment was performed at 1 Gcps, which results in a slightly smaller initial timing jitter in Fig. 4(c) compared to the results in Fig. 3(b).

To further improve the timing performance of the SNSPD system at a total count rate of approximately 1 Gcps, refined channel-to-channel timing alignment and time-walk correction were performed. Time-walk correction is an established approach for mitigating timing degradation in SNSPDs at high count rates[8, 32, 37, 38]. In this work, a first-order time-walk correction curve was calibrated individually for each channel, as shown in Fig. 4(a). The solid blue curve represents the average correction curve across all channels, while the shaded region indicates the corresponding standard deviation. Owing to the uniform readout architecture, the correction curves exhibit similar shapes across different channels, indicating good consistency in their time-walk characteristics. After applying the calibrated correction curves, the FW50%M of each channel was evaluated and compared with its uncorrected value, as summarized in Fig. 4(b). All channels exhibit an improvement in timing jitter, although the degree of improvement varies among channels. For reference, a no-pile-up timing jitter was also obtained by excluding detection events preceded by another event within a 50 ns interval, over which pulse pile-up is considered to introduce appreciable time walk. The corrected timing jitter of each channel approaches its corresponding no-pile-up reference, demonstrating the effectiveness of the time-walk correction. Figure 4(c) shows the combined timing distributions of the parallel detection system at 1 Gcps under three conditions: without correction, after time-walk correction, and using the no-pile-up reference. The corresponding measured FW50%M values are 83, 62, and 59 ps, respectively. After deconvolving the contributions from the picosecond laser and TDC, the corresponding intrinsic SNSPD-system timing jitters are 73, 47, and 43 ps, respectively. Compared with the initial uncorrected result of 89 ps obtained after coarse channel alignment in Fig. 3(b), the uncorrected FW50%M decreases to 83 ps following the refined channel alignment performed at 1 Gcps. After time-walk correction, the temporal distribution exhibits a substantially reduced tail on its right-hand side. A small residual tail remains even after correction and in the pile-up-free reference distribution and control measurements indicate that this residual asymmetry originates from the pulsed laser source rather than the SNSPD system.

Unlike the timing distributions in Fig. 3, which were obtained directly from the TDC coincidence measurements, the results in Fig. 4 were derived from timestamp data acquired by the TDC and subsequently processed offline. The TDC used in this work has a data-transfer limitation of 80 Mtags/s per unit. To accommodate this limitation, the timestamps of each channel were recorded in turn while all channels were operating in parallel, and the data were exported for subsequent processing. For future Earth-Moon deep-space optical communication applications, we are investigating the implementation of the calibrated time-walk correction curves directly in the TDC hardware, enabling corrected timestamps to be generated in real time without requiring offline processing.

## 3 Discussion and Conclusion

In summary, we demonstrate a high-throughput, high-temporal-resolution single-photon detection system that combines Gcps operation with 50-ps-class timing precision. The detector and its AC-coupled readout are co-designed so that the electrical memory of the readout matches the recovery time of the nanowire. This resolves the trade-off between count rate and timing jitter imposed by nanowire recovery dynamics and their interplay with readout circuitry. At a total count rate of 1 Gcps, the system achieves an absolute array-level detection efficiency of 54.8%, with a timing jitter of 47 ps FW50%M after time-walk correction and deconvolution of the contributions from the laser and TDC (62 ps before deconvolution). At low count rates, the system exhibits an average channel timing jitter of 17.1 ps and a maximum SDE of 75.1%. The detector channels have an average dead time of 7.1 ns, enabling a system-level 3-dB count rate of 2.2 Gcps and a maximum recorded count rate of 4.5 Gcps. These results are obtained through simultaneous operation of the active detector channels using a 50-μm-core multimode fiber (MMF) for optical coupling.

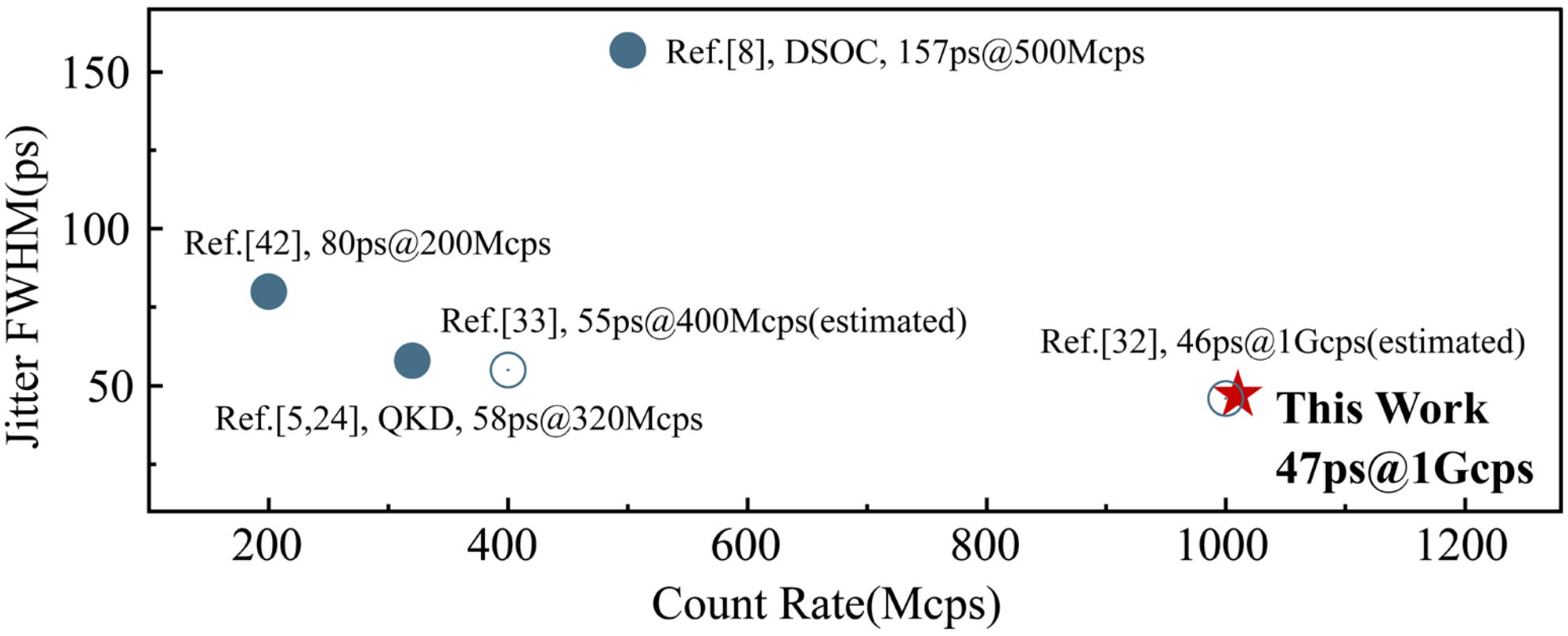

**Fig. 5**. Comparison of high-count-rate single-photon detection systems in terms of timing jitter and count rate. Solid circles represent experimentally measured performance achieved with simultaneous parallel operation of all active channels, whereas open circles represent system-level performance estimated by extrapolating single-channel measurements. The red star indicates the performance achieved in this work.

Figure 5 compares the count-rate-dependent timing performance of previously reported high-speed single-photon detection systems[5, 8, 24, 32, 33, 42]. To distinguish demonstrated system performance from projections based on individual detector measurements, solid circles are used for results obtained with all active channels operating simultaneously, whereas open circles denote system-level estimates extrapolated from single-channel characterization. For example, Ref. 32 reports a system with two readout configurations; however, the data plotted here correspond to measurements performed using a single 4 K amplifier, with the system-level performance extrapolated from individual-channel results rather than demonstrated through simultaneous operation of the complete array under that configuration. Ref. 8 and Ref. 32, which were developed for DSOC, employ DC-coupled readout to avoid operating-point shifts associated with conventional AC-coupled readout. The performance shown in Fig. 5 (this work, red star) follows from the co-design of the detector and its AC-coupled readout. Rather than removing the coupling capacitor, as in DC-coupled schemes, the MCR architecture matches the electrical memory of the readout to the recovery time of the detector, so that the detector, not its electronics, sets the operating point, without the noise penalty of DC coupling. The detector and its readout behave as one coupled system with matched time constants, and the count-rate ceiling is set by the nanowire dead time rather than by the readout electronics. MCR thus offers an alternative route to stable high-count-rate SNSPD operation, and opens a new path toward high-throughput, high-time-resolution single-photon detection. This work demonstrates an advanced SNSPD system in terms of the combined performance of count rate, timing resolution, and experimentally demonstrated parallel-channel operation.

The combined performance of high count rate, low timing jitter, and parallel-channel operation is particularly relevant to optical communication systems in which both photon throughput and temporal information are critical. For deep-space optical communication, where received photon fluxes can be limited and vary substantially with link conditions, high detection throughput provides the capacity to process increased photon fluxes, while precise timing resolution supports accurate photon-arrival-time estimation and temporal discrimination. In addition, the use of MMF coupling offers a practical approach to interfacing the detector with optical systems requiring flexible multimode optical connections. Beyond optical communication, the ability to acquire large numbers of photon events while preserving precise temporal information is also valuable for quantum photonics, time-resolved spectroscopy, and other photon-starved measurements.

Further development could extend the capabilities of this platform toward more demanding photonic applications. In particular, integrating spectral filtering with the multimode-fiber interface could suppress broadband background photons, including room-temperature blackbody radiation, thereby improving the signal-to-background ratio in photon-starved environments[29]. Meanwhile, closer integration of the detector array, cryogenic readout, and high-throughput timing electronics could improve system compactness, operational robustness, and scalability. Overall, this work demonstrates a practical single-photon detection platform that brings together Gcps-level throughput, 50 ps-class temporal precision, and multimode-fiber compatibility, offering promising opportunities for next-generation optical communication, quantum photonics, and time-resolved optical technologies.

# 4 Appendix

## Appendix A: Crosstalk Characterization

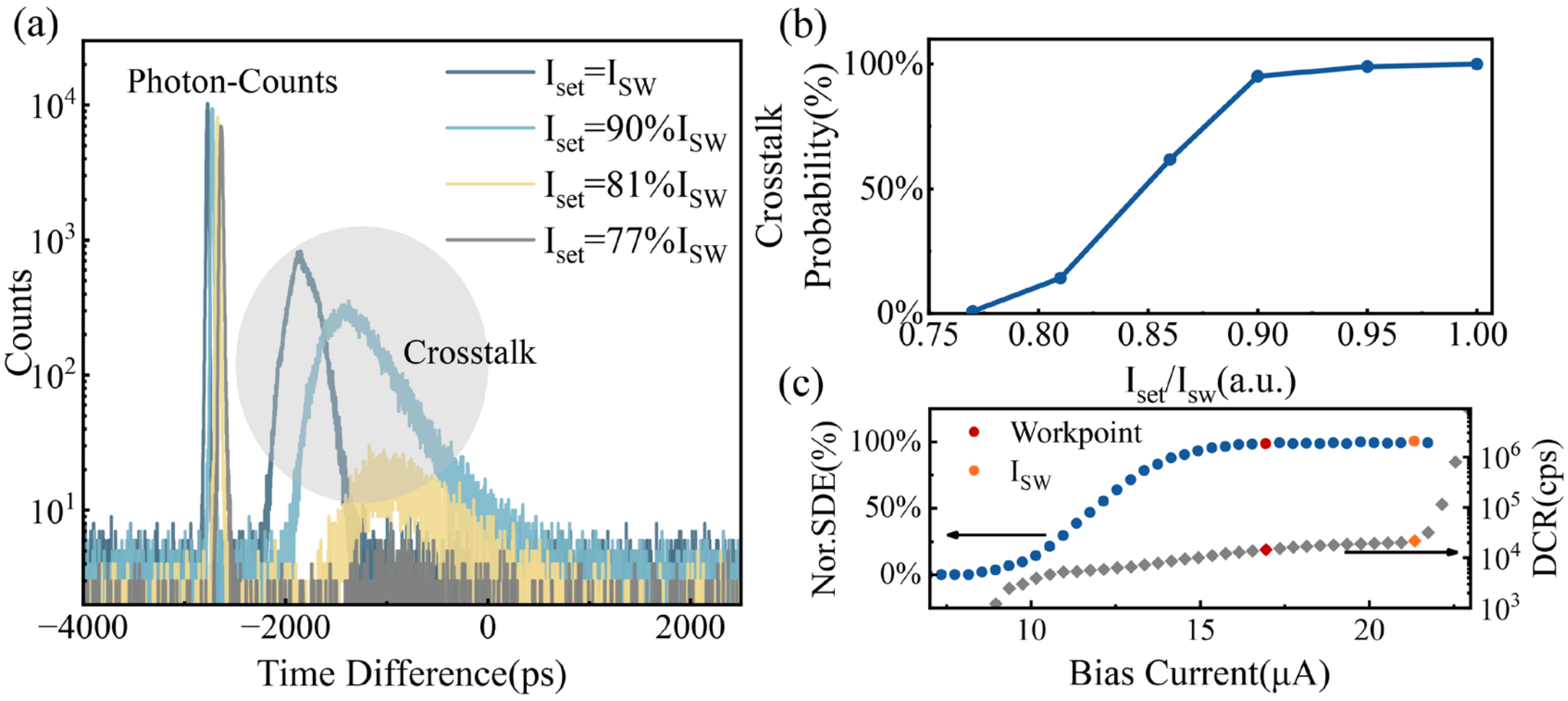

**Fig. A1**. Characterization of thermal crosstalk and determination of the operating point. (a) Normalized coincidence histograms measured at different bias currents. The sharp peak on the left corresponds to genuine photon detection events in the target channel, whereas the broader delayed peak on the right originates from false detection events induced by thermal crosstalk from adjacent nanowires. The thermal crosstalk peak is effectively suppressed by reducing the bias current. (b) Thermal crosstalk probability as a function of the normalized bias current. The probability decreases to below 1% at an operating point

of 0.77 $I_{sw}$. (c) Schematic illustration of the switching current and selected operating point. To maintain a thermal crosstalk probability below 1%, the operating point (red dot) is deliberately set below the switching current (orange dot).

In interleaved SNSPD arrays, the small spacing between adjacent nanowires can lead to thermal crosstalk when the detectors operate at relatively high bias currents. To characterize this effect, the target channel and its adjacent nanowires were biased simultaneously, and coincidence events between the target channel and the synchronization signal were recorded. As shown in Fig. A1(a), the coincidence histograms exhibit two distinct peaks. The sharp peak corresponds to genuine photon detection events in the target channel, whereas the broader peak, delayed by approximately 2-5 ns, arises from false detection events triggered by thermal crosstalk from adjacent nanowires. The relative contribution of this delayed peak decreases as the bias current is reduced. As shown in Fig. A1(b), the thermal crosstalk probability falls below 1% when the normalized bias current is set to 0.77 $I_{sw}$. Accordingly, as illustrated in Fig. A1(c), the operating point is deliberately selected well below the switching current to ensure sufficiently low thermal crosstalk during simultaneous multichannel operation. In addition, no observable electrical crosstalk was detected between channels, indicating effective electrical isolation within the array.

## Appendix B: SDE Characteristics

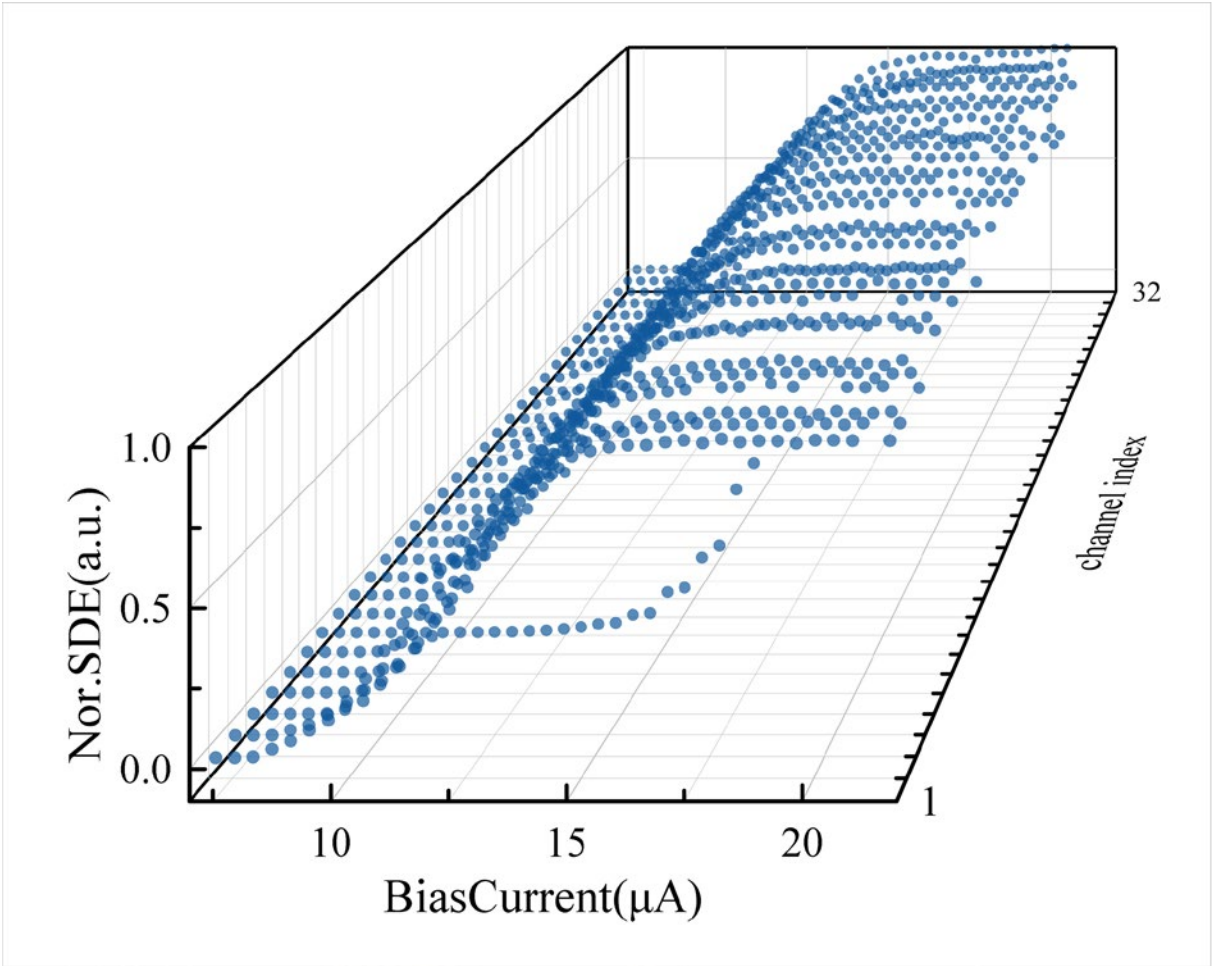

**Fig. A2**. Bias-current-dependent system detection efficiency (SDE) of all 32 detector channels, normalized to their respective maximum values. All channels except Channel 7 exhibit broad saturation plateaus as the bias current approaches the switching current $I_{sw}$, indicating stable high-efficiency operating regions across the detector array.

Figure A2 shows the SDE as a function of bias current for all 32 detector channels. All channels except Channel 7 exhibit broad saturation plateaus, indicating that high detection efficiency can be maintained over a relatively wide bias-current range. This behavior provides flexibility in selecting the operating points while maintaining high SDE across the detector array.

## Appendix C: Count-rate Calibration

The TDC used in this work has a sustained data-transfer limit of 80 Mtags/s per unit, while its hardware buffer can process events at up to 500 Mtags/s per unit. Count rates exceeding this limit were measured by applying an event divider at the TDC input, so that only a fraction 1/N of the events was recorded and the count rate was obtained as N times the recorded rate (N = 50). Because the divider discards events in a fixed sequence, retaining exactly one of every N events, the count rate obtained by scaling by N reproduces the true count rate without deviation. The divider was used only for the direct count-rate measurements, including the count-rate sweep in Fig. 2(g), and was disabled for all timestamp acquisitions. For the timing analysis at 1 Gcps, the timestamps of each channel were recorded in turn for 2 s while all 31 channels were operating in parallel; the per-channel count rate of about 32 Mcps is below the sustained data-transfer limit. The time-walk correction was then applied to these full-rate timestamps offline, so that the interval between consecutive recorded events is the true interval between consecutive detection events.

## Disclosures

The authors declare no competing financial interests.

## Code and Data Availability

The data that support the findings of this study are available from the corresponding author upon request.

## Acknowledgments

National Natural Science Foundation of China (U24A20320, 62401554, 62601786); Quantum Science and Technology-National Science and Technology Major Project (2023ZD0300100); State Key Laboratory of Materials for Integrated Circuits (SKLJC-Z2026-A03); Strategic Priority Research Program of Chinese Academy of Sciences (Grant No. XDA0520403).

## References

[1] Y.-A. Chen, Q. Zhang, T.-Y. Chen, W.-Q. Cai, S.-K. Liao, J. Zhang, K. Chen, J. Yin, J.-G. Ren, Z. Chen, et al., "An integrated space-to-ground quantum communication network over 4,600 kilometres", *Nature* **589** (7841), 214-219 (2021) https://doi.org/10.1038/s41586-020-03093-8.

[2] H.-S. Zhong, H. Wang, Y.-H. Deng, M.-C. Chen, L.-C. Peng, Y.-H. Luo, J. Qin, D. Wu, X. Ding, Y. Hu, et al., "Quantum computational advantage using photons", *Science* **370** (6523), 1460-1463 (2020) https://doi.org/10.1126/science.abe8770.

[3] X.-L. Zhou, J. Wang, Z.-M. Shen, D.-Y. Huang, S.-J. He, Q.-Y. Huang, Y.-J. Liu, Y.-S. Chen, Q. Jiang, C.-F. Li, et al., "Observation of multiphoton entanglement in resonance fluorescence", *Nat. Photonics* **20** (12), 1481-1487 (2026) https://doi.org/10.1038/s41566-026-02022-x.

[4] E. Caruccio, S. Roncallo, V. Cimini, R. Albiero, C. Pentangelo, F. Ceccarelli, G. Corrielli, R. Osellame, N. Spagnolo, L. Maccone, et al., "Quantum analogue-to-digital converter for phase estimation", *Nat. Photonics* **20** (12), 1488-1494 (2026) https://doi.org/10.1038/s41566-026-02050-7.

[5] F. Grünenfelder, A. Boaron, G. V. Resta, M. Perrenoud, D. Rusca, C. Barreiro, R. Houlmann, R. Sax, L. Stasi, S. El-Khoury, et al., "Fast single-photon detectors and real-time key distillation enable high secret-key-rate quantum key distribution systems", *Nat. Photonics* **17** (5), 422-426 (2023) https://doi.org/10.1038/s41566-023-01168-2.

[6] G.-W. Zhang, S.-T. Zheng, Y. Xiao, F.-X. Wang, W.-J. Ding, D.-P. Wang, P.-L. Hao, L. Zhang, J.-L. Chen, Y.-Y. Ding, et al., "5-GHz Chip-Based Quantum Key Distribution With 1 Mbps Secure Key Rate Over 150 km", *Laser Photonics Rev.* (2026) https://doi.org/10.1002/lpor.202503250.

[7] W. Li, L.-K. Zhang, H. Tan, Y.-C. Lu, S.-K. Liao, J. Huang, H. Li, Z. Wang, H.-K. Mao, B.-Z. Yan, et al., "High-rate quantum key distribution exceeding 110 Mb s–1", *Nat. Photonics* **17** (5), 416-421 (2023) https://doi.org/10.1038/s41566-023-01166-4.

[8] E. E. Wollman, J. P. Allmaras, A. D. Beyer, B. Korzh, M. C. Runyan, L. Narváez, W. H. Farr, F. Marsili, R. M. Briggs and G. J. Miles, "An SNSPD-based detector system for NASA's Deep Space Optical Communications project", *Opt. Express* **32(27)**, 48185-48198 (2024) https://doi.org/10.1364/OE.541425.

[9] D. M. Boroson, B. S. Robinson, D. V. Murphy, D. A. Burianek, F. Khatri, J. M. Kovalik, Z. Sodnik and D. M. Cornwell, "Overview and Results of the Lunar Laser Communication Demonstration", *Proc. SPIE* **8971**, 213-223 (2014) https://doi.org/10.1117/12.2045508.

[10] Z. Sodnik, C. Heese, P. D. Arapoglou, K. J. Schulz, I. Zayer, R. Daddato and S. Kraft, "Deep-space Optical Communication System (DOCS) for ESA's Space Weather mission to Lagrange orbit L5" presented at the 2017 IEEE International Conference on Space Optical Systems and Applications (ICSOS), 2017.

[11] X.-D. Zheng, P.-Y. Zhang, R.-Y. Ge, L.-L. Lu, G.-L. He, Q. Chen, F.-C. Qu, L.-B. Zhang, X.-L. Cai, Y.-Q. Lu, et al., "Heterogeneously integrated, superconducting silicon-photonic platform for measurement-device-independent quantum key distribution", *Adv. Photonics* **3** (5), 055002 (2021) https://doi.org/10.1117/1.AP.3.5.055002.

[12] M. Dhinwa, F. Nosrati, A. George, S. Sciara, R. Fazili, A. L. Marques Muniz, A. Bisianov, R. Lo Franco, W. J. Munro, M. Chemnitz, et al., "Quantum state processing through controllable synthetic temporal photonic lattices", *Nat. Photonics* **19** (1), 95-100 (2025) https://doi.org/10.1038/s41566-024-01546-4.

[13] R.-S. Cheng, Y.-Y. Zhou, S.-H. Wang, M.-H. Shen, T. Taher and H. X. Tang, "A 100-pixel photon-number-resolving detector unveiling photon statistics", *Nat. Photonics* **17** (1), 112-119 (2023) https://doi.org/10.1038/s41566-022-01119-3.

[14] J. Rapp, Y. Ma, R. M. A. Dawson and V. K. Goyal, "High-flux single-photon lidar", *Optica* **8** (1), 30-39 (2021) https://doi.org/10.1364/OPTICA.403190.

[15] S.-J. Chen, D.-K. Liu, W.-X. Zhang, L.-X. You, Y.-H. He, W.-J. Zhang, X.-Y. Yang, G. Wu, M. Ren, H.-P. Zeng, et al., "Time-of-flight laser ranging and imaging at 1550nm using low-jitter superconducting nanowire single-photon detection system", *Appl. Opt.* **52** (14), 3241-3245 (2013) https://doi.org/10.1364/AO.52.003241.

[16] J. Zhu, Y. Chen, L. Zhang, X. Jia, Z. Feng, G. Wu, X. Yan, J. Zhai, Y. Wu, Q. Chen, et al., "Demonstration of measuring sea fog with an SNSPD-based Lidar system", *Sci. Rep.* **7** (1), 15113 (2017) https://doi.org/10.1038/s41598-017-15429-y.

[17] Y. Xiao, S. Wei, J.-J. Xu, R.-Y. Ma, X.-Y. Liu, X.-F. Zhang, T. H. Tao, H. Li, Z.-Q. Wang, L. You, et al., "Superconducting Single-Photon Spectrometer with 3D-Printed Photonic-Crystal Filters", *ACS Photonics* **9** (10), 3450-3456 (2022) https://doi.org/10.1021/acsphotonics.2c01097.

[18] R.-S. Cheng, C.-L. Zou, X. Guo, S.-H. Wang, X. Han and H. X. Tang, "Broadband on-chip single-photon spectrometer", *Nat. Commun.* **10** (1), 4104 (2019) https://doi.org/10.1038/s41467-019-12149-x.

[19] A. McCarthy, G. G. Taylor, J. Garcia-Armenta, B. Korzh, D. V. Morozov, A. D. Beyer, R. M. Briggs, J. P. Allmaras, B. Bumble, M. Colangelo, et al., "High-resolution long-distance depth imaging LiDAR with ultra-low timing jitter superconducting nanowire single-photon detectors", *Optica* **12** (2), 168-177 (2025) https://doi.org/10.1364/OPTICA.544877.

[20] B. Korzh, Q.-Y. Zhao, J. P. Allmaras, S. Frasca, T. M. Autry, E. A. Bersin, A. D. Beyer, R. M. Briggs, B. Bumble, M. Colangelo, et al., "Demonstration of sub-3 ps temporal resolution with a superconducting nanowire single-photon detector", *Nat. Photonics* **14** (4), 250-255 (2020) https://doi.org/10.1038/s41566-020-0589-x.

[21] R. Marco, M. Marcello, P. Kevin Andres Herrera, H. Henri, B. Davide, G. Caterina, T. Alberto and V. Federica, "2GHz single photon avalanche diode detector for quantum key distribution applications" presented at the Proc.SPIE, 2025.

[22] T.-Z. Zhang, J. Huang, X.-Y. Zhang, C.-M. Ding, H.-Q. Yu, Y. Xiao, C.-L. Lv, X.-Y. Liu, Z. Wang,

L.-X. You, et al., "Superconducting single-photon detector with a speed of 5GHz and a photon number resolution of 61", *Photonics Res.* **12** (6), 1328-1333 (2024) https://doi.org/10.1364/PRJ.522714.

[23] Y. Xiao, J. Huang, D.-P. Wang, Z. Wan, H.-Q. Yu, S.-N. Wang, X.-Y. Liu, J.-M. Xiong, L.-Y. Li, L.-H. Lu, et al., "Superconducting nanowire single-photon detector array toward 10 Gcps", *Optica* **14** (1), 25-32 (2027) https://doi.org/10.1364/OPTICA.608434.

[24] G. V. Resta, L. Stasi, M. Perrenoud, S. El-Khoury, T. Brydges, R. Thew, H. Zbinden and F. Bussières, "Gigahertz Detection Rates and Dynamic Photon-Number Resolution with Superconducting Nanowire Arrays", *Nano Lett.* **23** (13), 6018-6026 (2023) https://doi.org/10.1021/acs.nanolett.3c01228.

[25] P. Hu, H. Li, L.-X. You, H.-Q. Wang, Y. Xiao, J. Huang, X.-Y. Yang, W.-J. Zhang, Z. Wang and X.-M. Xie, "Detecting single infrared photons toward optimal system detection efficiency", *Opt. Express* **28** (24), 36884-36891 (2020) https://doi.org/10.1364/OE.410025.

[26] D. V. Reddy, R. R. Nerem, S. W. Nam, R. P. Mirin and V. B. Verma, "Superconducting nanowire single-photon detectors with 98% system detection efficiency at 1550 nm", *Optica* **7** (12), 1649-1653 (2020) https://doi.org/10.1364/OPTICA.400751.

[27] J. Chang, J. W. N. Los, J. O. Tenorio-Pearl, N. Noordzij, R. Gourgues, A. Guardiani, J. R. Zichi, S. F. Pereira, H. P. Urbach, V. Zwiller, et al., "Detecting telecom single photons with 99.5−2.07+0.5% system detection efficiency and high time resolution", *APL Photonics* **6** (3), 036144 (2021) https://doi.org/10.1063/5.0039772.

[28] C.-M. Ding, X.-Y. Zhang, J.-M. Xiong, Y. Xiao, T.-Z. Zhang, J. Huang, H.-X. Xu, X.-Y. Liu, L.-X. You, Z. Wang, et al., "Photon-Number-Resolving Single-Photon Detector with a System Detection Efficiency of 98% and Photon-Number Resolution of 32", *ACS Photonics* **12** (9), 4924-4931 (2025) https://doi.org/10.1021/acsphotonics.5c00508.

[29] H.-X. Xu, J.-M. Xiong, C.-M. Ding, Z.-Y. Shu, Y.-C. Li, J.-X. Chen, D.-P. Wang, X.-Y. Liu, Y. Xiao, L.-X. You, et al., "Multimode-fiber-coupled superconducting nanowire single-photon detector for free-space quantum applications", *Photonics Res.* **14** (8), 3268 (2026) https://doi.org/10.1364/prj.590928.

[30] A. S. Mueller, B. Korzh, M. Runyan, E. E. Wollman, A. D. Beyer, J. P. Allmaras, A. E. Velasco, I. Craiciu, B. Bumble, R. M. Briggs, et al., "Free-space coupled superconducting nanowire single-photon detector with low dark counts", *Optica* **8** (12), 1586-1587 (2021) https://doi.org/10.1364/OPTICA.444108.

[31] W.-J. Zhang, J. Huang, C. Zhang, L.-X. You, C.-L. Lv, L. Zhang, H. Li, Z. Wang and X.-M. Xie, "A 16-Pixel Interleaved Superconducting Nanowire Single-Photon Detector Array With A Maximum Count Rate Exceeding 1.5 GHz", *IEEE Transactions on Applied Superconductivity* **29** (5), 1-4 (2019) https://doi.org/10.1109/TASC.2019.2895621.

[32] I. Craiciu, B. Korzh, A. D. Beyer, A. Mueller, J. P. Allmaras, L. Narváez, M. Spiropulu, B. Bumble, T. Lehner, E. E. Wollman, et al., "High-speed detection of 1550 nm single photons with superconducting nanowire detectors", *Optica* **10**, 183 (2023) https://doi.org/10.1364/optica.478960.

[33] J.-R. Tan, H.-C. Li, L.-B. Zhang, Y.-T. Zhang, Q. Chen, H. Wang, Y. Dai, Z.-H. Wang, Q.-Y. Zhao, X.-Q. Jia, et al., "Achieving GHz system detection rate of photons in highly uniform responding superconducting nanowires coupled with multimode fiber", *APL Photonics* **10** (10), 106113 (2025) https://doi.org/10.1063/5.0279182.

[34] A. J. Kerman, D. Rosenberg, R. J. Molnar and E. A. Dauler, "Readout of superconducting nanowire single-photon detectors at high count rates", *Journal of Applied Physics* **113** (14), 144511 (2013) https://doi.org/10.1063/1.4799397.

[35] I. E. Zadeh, J. W. N. Los, R. B. M. Gourgues, V. Steinmetz, G. Bulgarini, S. M. Dobrovolskiy, V.

Zwiller and S. N. Dorenbos, "Single-photon detectors combining high efficiency, high detection rates, and ultra-high timing resolution", *APL Photonics* **2** (11) (2017) https://doi.org/10.1063/1.5000001.

[36] D.-P. Wang, Y. Xiao, J.-M. Xiong, C.-R. Wang, Z. Wan, H.-X. Xu, C.-M. Ding, J. Huang, L.-X. You and H. Li, "Timing jitter induced by stochastic baseline fluctuations in high-count-rate superconducting nanowire single-photon detectors", *Phys. Rev. Appl.* **26** (2), 024049 (2026) https://doi.org/10.1103/8yf7-blyh.

[37] A. Mueller, E. E. E. Wollman, B. Korzh, A. D. D. Beyer, L. Narvaez, R. Rogalin, M. Spiropulu and M. D. D. Shaw, "Time-walk and jitter correction in SNSPDs at high count rates", *Appl. Phys. Lett.* **122** (4) (2023) https://doi.org/10.1063/5.0129147.

[38] D.-P. Wang, Y. Xiao, Z. Wan, C.-M. Ding, H.-X. Xu, J. Huang, J.-M. Xiong, L.-X. You and H. Li, "Origins and correction of secondary peaks in timing jitter of high-speed superconducting nanowire single-photon detectors", *Appl. Phys. Lett.* **128** (16), 162601 (2026) https://doi.org/10.1063/5.0323786.

[39] D.-P. Wang, J.-M. Xiong, J. Huang, H. Liu, H.-J. Wang, H.-X. Xu, H.-Q. Yu, L.-X. You and H. Li, "A Memory-Configurable Readout Architecture for High-Count-Rate Superconducting Nanowire Single-Photon Detectors", *arXiv preprint arXiv: 2612.01104* (2026)

[40] Y. Xiao, Z. Wan, D.-P. Wang, J.-J. Zhu, H.-Q. Yu, S.-N. Wang, Z.-Y. Shu, C.-M. Ding, H.-X. Xu, J. Huang, et al., "A Scalable Platform for Massively Parallel Superconducting Single-Photon Detection", *Laser Photonics Rev.* **n/a** (n/a), e71972 (2026) https://doi.org/https://doi.org/10.1002/lpor.71972.

[41] H. Liu and H. Li, "How SNSPD enabled China’s first high-speed Earth-Moon laser communication across 400 000 kilometers", *Journal of Functional Materials and Devices* **32** (5), 052313-052311-052313-052314 (2026)

[42] L. Stasi, T. Taher, G. V. Resta, H. Zbinden, R. Thew and F. Bussières, "Enhanced Detection Rate and High Photon-Number Efficiencies with a Scalable Parallel SNSPD", *ACS Photonics* **12** (1), 320-329 (2025) https://doi.org/10.1021/acsphotonics.4c01680.